\documentclass[12pt,a4paper,oneside]{article}
\usepackage{enumitem}
\usepackage{latexsym,epsfig,graphics,amsmath,amssymb}
\usepackage{titlesec}
\usepackage[ansinew]{inputenc}
\usepackage{array}
\usepackage{tikz}
\usetikzlibrary{positioning,shapes.geometric,arrows.meta}
\usepackage{subcaption}
\usepackage{float}
\usepackage{placeins}
\usepackage{adjustbox}
\usepackage{circuitikz}
\usepackage{xcolor}
\usepackage{caption}
\usepackage{color}
\usepackage{amscd}
\usepackage{amsxtra}
\usepackage{longtable}
\usepackage{amstext}
\usepackage{pdflscape}
\usepackage{cite}
\usepackage{lscape}
\usepackage{graphicx}
\usepackage{amsfonts,amsthm,epstopdf,titling,url}
\usepackage[a4paper, total={6.3in, 9.4in}]{geometry}
\usepackage{lmodern}
\usepackage{tikz-cd}
\usepackage{authblk}
\usepackage[colorlinks=true,
linkcolor=blue,
citecolor=blue,
urlcolor=blue]{hyperref}

\usepackage[T1]{fontenc}
\theoremstyle{definition}

\numberwithin{equation}{section}

\theoremstyle{definition}

\providecommand{\U}[1]{\protect\rule{.1in}{.1in}}
\definecolor{Nav}{HTML}{012A4A}   
\definecolor{Teal}{HTML}{118AB2}  

\tikzset{
	gate/.style = {
		draw=Nav, thick,
		fill=Teal!18,
		minimum width=2.2cm,
		minimum height=1.1cm,
		rounded corners=1pt
	},
	io/.style = {font=\small, text=Nav}
}
\title{ Viaggiu holographic dark energy with future event horizon: Statefinder and $Om$ diagnostic } 

\author[a]{Shikha Srivastava}
\author[a]{Mohammad Uvaish}
\author[b]{Umesh Kumar sharma}

\affil[a]{Department of Mathematics, Aligarh Muslim University, Aligarh, Uttar Pradesh, India}
\affil[b]{ Department of Mathematics, Institute of Applied Sciences and Humanities,\\ GLA University, Mathura 281406, Uttar Pradesh, India}

\date{}

\begin{document}
	
	\maketitle
    \begin{abstract}
	We investigate the statefinder and $Om(z)$ diagnostics of the Viaggiu holographic dark energy (VHDE) model with the future event horizon as the infrared (IR) cutoff in a spatially flat Universe. The geometrical evolution of the model is described using the statefinder pair $(r,s)$, which is a useful geometrical diagnostic for discriminating between different dark energy scenarios, while the $Om(z)$ diagnostic provides a complementary approach to examining the dynamical behavior of dark energy. The evolutionary trajectories of the statefinder parameters in the $(r,s)$, $(r,q)$, and $(s,q)$ planes are analyzed for the VHDE model corresponding to different values of the model parameter $\delta$. The $Om(z)$ diagnostic is also employed for different values of $\delta$ to further characterize the cosmological evolution of the VHDE model. The combined diagnostics classify the VHDE model geometrically and dynamically, distinguishing it from other dark energy (DE) models and providing further insight into its cosmic evolution.\\
	
	\end{abstract}
	
	\section{Introduction}
	      According to observational data \cite{Riess1998, Perlmutter1999, deBernardis2000,Percival2001,Aghanim2020}, the expansion of the Universe is currently accelerating.
	        This cosmic event has been explained by a number of models, but none of them have been able to offer a comprehensive explanation that is consistent with all of the current observations of astronomy. Cosmologists have linked the Universe's accelerating expansion to a mysterious type of energy known as dark energy (DE).
	       Bah-call et al. \cite{Bahcall1999} originally used this expression in a research paper. The $\Lambda$CDM model is largely accepted as the standard cosmological model due to its good fit to existing observations. In the $\Lambda$CDM framework, $\Lambda$ represents the cosmological constant. It is related with dark energy (DE) and is responsible for the accelerated expansion of the Universe.  The cold dark matter CDM component is described as pressure-free dust, which plays an important role in the formation of large-scale cosmic structures and helps to link galaxies together. Observational data indicate that the dark sector contributes nearly ninety-six percent of the Universe's total energy content, with dark energy accounting for about sixty-eight percent and dark matter for twenty-eight percent. Nevertheless, the nature of dark energy is still poorly understood, and it continues to be one of the main mysteries of contemporary cosmology.
	      Despite its success, the cosmological constant confronts significant theoretical obstacles, including the cosmic coincidence and fine-tuning problems \cite{Weinberg1989, Steinhardt1999, Peebles2003, Padmanabhan2003}.
	      
	      Recently, cosmologists have uncovered various problems to the $\Lambda$CDM model, including the $H_8$ (Hubble tension) and the $S_8$ tension (structure formation anomaly) \cite{Verde2019, Riess2019, DiValentino2021, Riess2022}. Moreover, a number of phenomena at galactic and sub-galactic sizes are predicted by numerical simulations based on the $\Lambda$CDM model, which seem to be at odds with observations. The missing-satellite, core-cusp, and too-big-to-fail issues are among the challenges the $\Lambda$CDM model faces on tiny cosmological scales in addition to these tensions. These disparities collectively are referred regarded as the ``small-scale crisis of cosmology''. Readers can consult the reviews \cite{Perivolaropoulos2022, Mavromatos2022} for a thorough explanation of these problems.
	      The literature has thoroughly examined a number of other scenarios, however when compared to observational data, none of these models clearly outperform the $\Lambda$CDM model \cite{Copeland2006, Frieman2008, Caldwell2009, Silvestri2009, Li2011}.
	       
	       Inspired by the application of the holographic principle (HP) to cosmology, the holographic dark energy (HDE) paradigm has arisen as an alternative framework for solving the dark energy (DE) problem. This method offers a theoretical foundation for investigating the characteristics and genesis of DE within the context of holography.
	       In 1993, 't Hooft \cite{tHooft1993} expressed the idea that information in a volume of space can be represented as a hologram, leading to a theory on the space's border. After that, Susskind \cite{Susskind1995} proposed an interpretation of HP in the framework of string theory. The AdS/CFT correspondence, a hypothesis proposed by Maldacena \cite{Maldacena1999}, is generally regarded as the most successful implementation of the holographic principle. In 2004, M. Li used the holographic concept to the dark energy problem and proposed the first holographic dark energy (HDE) model \cite{Li2004}. Li used the holographic principle in his groundbreaking work to establish a relationship between the dark energy density and the cosmological length scale, such that $\rho_{d}$ is proportional to $M_p^2L^{-2}$, where $M_{p}=\sqrt{\frac{c\hbar}{8\pi G}}$ represents the decreased Planck mass and $G$ denotes Newton's gravitational constant. The Hubble horizon and particle horizon were first proposed as potential infrared (IR) cutoffs, but neither option could account for the observed late-time accelerated expansion of the Universe.  The future event horizon was later suggested by Li as the proper IR cutoff, and the resulting HDE model was found to be in good agreement with the then-available observational evidence. As a result, the HDE framework became a feasible and promising substitute for the conventional $\Lambda$CDM model. Furthermore, HDE situations have been proven to be free of possible issues that may occur in modified gravity theories \cite{Akrami2021}.
	       
	       A large number of HDE models have been proposed by merely changing the functional form of the underlying entropy. The non-extensive entropy put forth by Tsallis \cite{Tsallis1988}, the relativistic entropy put forth by Kaniadakis \cite{Kaniadakis2002, Kaniadakis2005}, power law corrected entropies \cite{Das2008, Radicella2010}, and the quantum-gravity corrected entropy put forth by Barrow \cite{Barrow2020} are a few of the extensively researched modified entropies.
	       Several holographic dark energy (HDE) models have been created using modified entropy formalisms, including Tsallis \cite{Saridakis2018, Sadri2019}, Kaniadakis \cite{Drepanou2022, Hernandez2022, Luciano2025a}, power-law \cite{Telali2022}, and Barrow \cite{Saridakis2020} entropies. There is a parameter in these modified entropy formalisms that describes the deviation from the conventional Bekenstein-Hawking (BH) entropy. The aforementioned HDE models, along with some less-explored scenarios, such as the Rényi \cite{Moradpour2018} and Sharma-Mittal \cite{Jahromi2018} HDE models, have been investigated using different cosmological length scales and in the context of interacting dark matter (DM); see, for example, the recent study \cite{Luciano2026}. Readers can consult the thorough review by Wang, Y. Wang, and M. Li \cite{Wang2017}, along with the references therein, for a thorough explanation of the HDE model and its several extensions. Recent research has presented an extended description of horizon entropy, which offers a thermodynamic perspective on FLRW cosmology in general gravitational theory. This technique relates cosmological field equations to thermodynamic features of the dynamical apparent horizon (AH) \cite{Nojiri2024, sNojiri2024, Odintsov2025, Luciano2025, Luciano2004, Leizerovich}. The many entropy formulations discussed above can be obtained as particular examples of the generalized entropy.

	        However, on the other hand, the challenge of differentiating between the different competitors has emerged as an increasing number of dark energy models have been developed to understand or describe the cosmic acceleration. A reliable and robust diagnostic for dark energy models is required to distinguish between conflicting cosmological scenarios involving dark energy. Sahni et al. \cite{Sahni2003} proposed the ``statefinder'' diagnostic concept, which uses the parameter pair $\left\{r,s\right\}$. We consider the statefinder parameters that contain the scale factor's third derivative. The statefinder pair $\left\{r,s\right\}$ is defined as:
	       \begin{align}
	       	r=\frac{\dddot{a}}{aH^3}, \qquad s=\frac{r-1}{3\left(q-\frac{1}{2}\right)}.
	       	\label{eq:1.1}
	       \end{align}
	      where $a$, $H$, and $q$ are the scaling factor, Hubble, and deceleration parameters, respectively.
	       
	      The statefinder parameters can be a useful tool for differentiating between various DE models because they include the higher derivative of the scale factor. it is worth nothing that the statefinder pair $\left\{r,s\right\}=\left\{1,0\right\}$ corresponds to the $\Lambda${CDM} framework and it can be used to distinguish the difference between a given DE model from the $\Lambda${CDM} framework in the $\left(r-s\right)$ plan. Zhang \cite{Zhang2005} proposed the statefinder diagnostic to distinguish HDE models from $\Lambda${CDM} based on distinct best-fit values of constant $c$, which is crucial in HDE modeling. Shikha \cite{Srivastava2020} presented the Tsallis Agegraphic Dark Energy (TADE) concept, whereas Sharma \cite{Sharma2020} introduced the New Tsallis Agegraphic Dark Energy (NTADE) model. The statefinder diagnostic has been studied for these and other models \cite{Srivastava:2020sbp,Sharma:2020mmn}.
	      
	      In this work, we examine the dynamical properties of the Viaggiu holographic dark energy (VHDE) model through the statefinder and $Om(z)$ diagnostic approaches. The theoretical basis of VHDE originates from the generalized Bekenstein-Hawking (BH) entropy proposed by Viaggiu \cite{Viaggiu2014,Viaggiu2015}. Building on this entropy prescription, Saha et al. \cite{Saha2026} recently formulated the VHDE model, which was subsequently confronted with the latest DESI DR2 observations by Halder et al. \cite{Halder2026}. These recent developments provide motivation for a more detailed investigation of the dynamical evolution of VHDE and its behavior relative to the standard $\Lambda$CDM cosmology.
	      
	      An important aspect of the VHDE framework is the choice of the infrared (IR) cutoff. In the corresponding analysis, the Hubble horizon and the future event horizon are considered as possible characteristic length scales. When the Hubble horizon is adopted as the IR cutoff in a non-interacting dark sector, the resulting cosmic evolution is characterized by a dust-dominated behavior. Introducing an interaction between dark energy (DE) and dark matter (DM), however, leads to a scenario compatible with an Einstein static universe. In contrast, the use of the future event horizon as the IR cutoff within the non-interacting VHDE framework leads to a more appropriate description of the late-time evolution of the Universe. This result is also in accordance with recent studies of conventional holographic dark energy employing a similar characteristic length scale \cite{Tang2024, Mandal2025}.
	      
	      To investigate the dynamical nature of VHDE in greater detail, the statefinder diagnostic provides a useful geometrical framework for comparing the cosmic evolution of different dark energy models. In particular, it enables the evolutionary behavior of VHDE to be examined in relation to the standard $\Lambda$CDM model and can therefore help identify differences in their expansion histories. In the present study, we employ this diagnostic to explore the evolution of VHDE and to determine how its dynamical trajectory compares with that of $\Lambda$CDM.
	      
	      Alongside the statefinder approach, the $Om(z)$ diagnostic has emerged as a useful model-independent method for examining the nature of dark energy and testing possible departures from the $\Lambda$CDM framework. Sahni et al. \cite{Sahni2008} introduced the $Om(z)$ diagnostic as a tool for characterizing dark energy through the redshift dependence of the corresponding diagnostic quantity. Since then, the method has been applied and developed in several directions. Seikel et al. \cite{Seikel2012} investigated the consistency of $\Lambda$CDM by reconstructing $Om(z)$ non-parametrically with Gaussian processes using Type Ia supernovae and Hubble parameter observations. Later, Sahni et al. \cite{Sahni2014} employed an improved diagnostic technique together with BAO observations to examine the $\Lambda$CDM hypothesis and explore indications of an evolving dark energy component. Their analysis suggested the possibility of departures from the standard cosmological picture and provided indications of dynamical dark energy. Further applications of diagnostic techniques have incorporated complementary observational probes. Ding et al. \cite{Ding2015} combined gravitational lensing, Type Ia supernovae, and BAO observations to investigate the evolution of dark energy. Zheng et al. \cite{Zheng2016} subsequently examined the $Om$ diagnostic and its related forms using observational data, demonstrating the usefulness of such diagnostics in studying the expansion history and dark energy behavior.
	      
	      More recent investigations have focused on generalized parameterizations of the $Om(z)$ diagnostic in order to provide alternative ways of identifying departures from $\Lambda$CDM. Myrzakulov et al. \cite{Myrzakulov2023} proposed a power-law representation of the diagnostic, given by $Om(z)=\alpha\left(1+z\right)^n$, where $\alpha$ and $n$ are parameters that characterize deviations from the standard cosmological scenario. Subsequently, Myrzakulov et al. \cite{Myrzakulov2025} considered a logarithmic parameterization of $Om(z)$ to provide another means of describing possible deviations from the $\Lambda$CDM framework. The Chevalier-Polarski-Linder (CPL) parameterization is another widely investigated description of evolving dark energy and has also been considered in connection with the $Om(z)$ diagnostic \cite{Qi2018}.
	      
	      Motivated by these developments, the present work performs a detailed dynamical analysis of the VHDE model using both statefinder and $Om(z)$ diagnostics. The statefinder analysis is used to characterize the geometrical evolution of VHDE and compare its trajectory with the $\Lambda$CDM model, while the $Om(z)$ diagnostic provides an additional perspective on the effective behavior of dark energy and its possible departure from the standard cosmological scenario. The combined analysis therefore offers a complementary assessment of the viability and dynamical characteristics of the VHDE model.

	       This is how the paper is structured. The VHDE model's formulation and essential components are presented in \hyperref[sec:2]{Section~\ref*{sec:2}}. In \hyperref[sec:3]{Section~\ref*{sec:3}}, the statefinder diagnostic is used to analyze the geometrical aspects of the proposed framework.
	        \hyperref[sec:4]{Section~\ref*{sec:4}} discusses the geometrical diagnostic to examine the cosmological evolution of the proposed model.
	     Lastly, \hyperref[sec:5]{Section~\ref*{sec:5}} summarizes the key findings and closing thoughts.

	       \section{Review of VHDE model}
	       \label{sec:2}
	     In an asymptotically flat spacetime under static conditions, the entropy (S) associated with a spherical region of areal radius (R) and energy (E) cannot exceed a universal upper bound $S_{\max}$, according to the Bekenstein argument \cite{Benkenstien1981}. This entropy bound is expressed as
	       \begin{align}
	       	S\leq S_{max}=\frac{2\pi k_{B}RE}{c\hbar}.
	       	\label{eq:2.1}
	       \end{align}
	       In accordance with \cite{Susskind1995}, the greatest black hole that can fit inside a spherical region of radius (R) determines the maximum energy that can be contained within that region. The associated maximum energy may therefore be expressed as $E_{\max}=Mc^2=\frac{c^4R}{2G}$, where $M$ stands for the black hole's ADM mass. Therefore, using the Bekenstein bound (\ref{eq:2.1}), we obtain the Bekenstein--Hawking entropy expression
	       \begin{align}
	        S_{BH}=S_{max}=k_{B}\frac{A_{h}}{4L^{2}_{P}},
	        \label{eq:2.1a}
	    \end{align}
	         here, the Planck length is represented by $L_p$, while the area of the black-hole horizon is denoted by $A_{h}=4\pi R^2$. The above relation is found in the context of a static, asymptotically flat spacetime, where the Hubble parameter $H$ is zero.
	         
	      In the case of an expanding Universe, the situation changes significantly. As a matter of fact, the information, or energy content, within a certain area is indicated by its entropy. Furthermore, black hole production is more challenging because to the universe's expansion, requiring more localized energy than in the static situation. Clearly, greater entropy is implied by greater energy. Viaggiu \cite{Viaggiu2014, Viaggiu2015} used theorems pertaining to the development of trapped surfaces in order to quantify the increased entropy associated with the static configuration.
	       Specifically, in a Friedmann flat context, if a sphere $\sum$ with proper radius $L$, proper area $A=4\pi L^2$, and a pure trace extrinsic curvature has a mass excess $\delta M$ given by \begin{align} \delta M\frac{G}{c^2}<\frac{L}{2}+\frac{AH}{4\pi c}, \label{eq:2.2} 
	       \end{align} 
	       then $\sum$ is not trapped. We obtain the expression for the entropy $S_{\sum}$ within $\sum$ by applying the Bekenstein bound (\ref{eq:2.1}) with $E_{max}=c^2\delta M$ and $R=L$:
	       
	     \begin{align}
	     	S_{\sum}=k_{B}\frac{A}{4L^{2}_{P}}+\frac{3k_{B}}{2cL^{2}_{P}}VH,
	     	\label{eq:2.3}
	     \end{align}
	     Here, $V$ is the black hole's effective geometric volume measured at its outer apparent horizon, and $H$ stands for the Hubble flow. The formulation of the first law of thermodynamics at the apparent horizon $L_{h}$ has been studied in \cite{Viaggiu2014, Viaggiu2015} using the entropy (\ref{eq:2.3}). The VHDE model was developed by \cite{Saha2026} using the expression (\ref{eq:2.3}). The upper bound $\rho_{d}$ of the quantum zero-point energy density resulting from an ultraviolet (UV) cut-off is used as the starting point. More specifically, according to \cite{Li2004, Wang2017, Benkenstien1981}, $\rho_{d}$ should not be greater than the maximal mass of a black hole residing inside $L$ in a region of appropriate size $L$. Formulas consist of:
	     
	     \begin{align}
	     	\frac{L^4 \rho_{d}}{M^{2}_{P}}\leq S,
	     	\label{eq:2.4}
	     \end{align}
	     where $M_{p}=\sqrt{\frac{c\hbar}{8\pi G}}$ refers to the reduced Planck mass and $S$ represents the entropy. Using gravitational units with $G, c, \hbar, k_{B}$ equal to 1 and formula (\ref{eq:2.3}) with $S_{\sum}=S$ in expression (\ref{eq:2.4}), we get \cite{Saha2026}.
	     
	     \begin{align}
	     	S=\pi L^2+ 2\pi L^3 H.
	     	\label{eq:2.5}
	     \end{align}
	     Using the entropy formula (\ref{eq:2.5}) and inequality (\ref{eq:2.4}) saturated with the maximum allowed $L$, we obtain 
	    \begin{align}
	    	\rho_{d}=\frac{\delta^{2}}{8\pi}L^{-4}(\pi L^2+2\pi HL^3),
	    	\label{eq:2.6}
	    \end{align}   
	    where $\delta^2$ represents a positive numerical constant (for further information, see \cite{Saha2026}).
	    
	    In \cite{Saha2026}, the HDE expression (\ref{eq:2.6}) was first considered with the Hubble horizon as the IR cutoff, $L=H^{-1}$. For this reason, the findings in \cite{Saha2026} demonstrate that the current cosmological data cannot be explained by the VHDE model when the apparent horizon is adopted as the IR cutoff. With the future event horizon as the IR cutoff, the HDE model reproduces cosmic acceleration while also fitting well to current cosmological data (e.g., \cite{Saha2026, Cruz2020} and related references).
	    
	    It is now required to compare with other HDE models that have been lately explored. Firstly, we emphasize that the Viaggiu entropy formula (\ref{eq:2.5}) only includes the Bekenstein-Hawking one in the static scenario $(H=0)$, in which there are no dynamical degrees of freedom associated with the universe's expansion. In actuality, Viaggiu entropy is the sum of the Bekenstein Hawking formula and a volume term, where the Bekenstein–Hawking contribution is non-extensive (non-additive), whereas the volume term is extensive. Hence, Viaggiu entropy shows non-extensive behavior. Furthermore, general relativity theories concerning BH forms in expanding Friedmann universes provide a strong physical motivation for Viaggiu entropy. The so-called Barrow $\Delta$ entropy and Tsallis-Cirto $\delta$ entropy are examined by the authors in \cite{Cimdiker2025}. The HDE density $\rho_{HDE}$ in \cite{Cimdiker2025} appears as $\rho_{HDE}\sim S(L)L^{-4}$: the $\rho_{d}$ taken into consideration in this study may be derived by substituting expression (\ref{eq:2.5}) for $S(L)$, resulting in the VHDE density provided in \hyperref[eq:2.6]{Eq.~\ref*{eq:2.6}}. Furthermore, in \cite{Cimdiker2025}, $S(L)$ is selected for Barrow entropy as $S_{B}L\sim L^{1+\Delta}$, where $\Delta$ represents the Barrow exponent constrained by $0\leq\Delta\leq 1$. We have $\Delta=2(\delta-1)$ for the Tsallis–Cirto entropy. The Barrow/Tsallis-Cirto entropy scales extensively with volume when $\Delta=1$ (or $\delta=\frac{3}{2}$), but the expression (\ref{eq:2.5}) cannot be recovered for any value of $\Delta$. Stated differently, the only way to obtain the Viaggiu entropy (\ref{eq:2.5}) is to add two Barrow entropies, namely $S_{B_{1}}(\Delta=0)+S_{B_{2}}(\Delta=1)$. Similar analysis can be used to the entropic proposals presented in \cite{Nojiri2022,Oditsov2023}. In \cite{Nojiri2022}, the entropy $S(L)$ is taken into consideration using $S(L)\sim(1+k_{1}S(L))^\beta-(1+k_{2}S(L))^{-\beta}$, where $S(L)$ is the Bekenstein-Hawking one and $\left\{k_1,k_2,\beta\right\}$ are positive constants. In this situation as well, the expression in (\ref{eq:2.5}) cannot be recovered. Lastly, in \cite {Oditsov2023}, $S(L)$ given by the Bekenstein-Hawking entropy is substituted with $tanh(S(L))$ in order to get a finite entropy at the bounce $H(t)=0$. Additionally, in this situation, the expression (\ref{eq:2.6}) cannot be obtained. In summary, as noted in \cite{Cimdiker2025, Nojiri2022, Oditsov2023}, the VHDE model is a physically motivated cosmological model that differs structurally from existing entropic models and has not yet been examined in current literature. 
	    
	    \section{Calculation of statefinder diagnostic in the VHDE with future event horizon as IR cut-off}
	    \label{sec:3}
	    The future event horizon is a cosmological length scale that can arise in an accelerating universe. In terms of mathematics, it is represented as \cite{Faraoni2015}	
	    \begin{align}
	    	R_{E}=a(t)\int_{t}^{\infty}\frac{dt}{a(t)}=a\int_{a}^{\infty}\frac{da}{Ha^2}=a\int_{x}^{\infty}\frac{dx}{Ha}.
	    	\label{eq:3.1}
	    \end{align}
	    Physically, the appropriate distance to the furthest event that a moving observer can ever witness is represented by the future event horizon \cite{Faraoni2015}.

	    As a result of \cite{Saha2026}. In \hyperref[eq:2.6]{Eq.~\ref*{eq:2.6}}, if we take the future event horizon as the IR cutoff, i.e., $L=R_{E}$, the density of DE can be expressed as
	    \begin{align}
	    	\rho_{d}=\frac{\delta^2}{8R^{2}_{E}}\left(1+2HR_{E}\right).
	    	\label{eq:3.2}
	    \end{align}
	    The EoS (Equation of State) of dark energy, when there is no interaction between dark energy and dark matter, can be expressed as
	     
	    \begin{align}
	    	\omega_{d}=-\frac{\Omega^{\prime}_{d}}{3\Omega_{d}\left(1-\Omega_{d}\right)},
	    	\label{eq:3.3}
	    \end{align}
	    where $\Omega_d$ represents the dimensionless density parameter of dark energy.
	    
	   It is clear that in order to understand the EoS $\omega_{d}$, we must find $\Omega_{d}^{\prime}$.
	 Firstly, we compute the derivative of the dark energy density with respect to time \cite{Saha2026} as given in \hyperref[eq:3.2]{Eq.~\ref*{eq:3.2}}.
	    \begin{align}
	    	\dot{\rho_{d}}=\frac{\delta^2}{4R^{3}_{E}}\left[1+R^{2}_{E}\left(\dot{H}-H^2\right)\right].
	    	\label{eq:3.4}
	    \end{align}  
	    After that, we compute the time derivative of $\Omega_d$ as given in \cite{Saha2026}.
	    \begin{align}
	    	\dot{\Omega_{d}}=\frac{2\pi 
	    	\delta^2}{3H^2 R^{2}_{E}}\left[-R_{E}\left(\dot{H}+H^2\right)+\frac{1}{R_{E}}-\frac{\dot{H}}{H}\right].
	    	\label{eq:3.5}
	    \end{align}
	    By calculating the derivative of $\Omega_d$ with respect to $\ln a$, the above equation can be written as
	    \begin{align}
	    	\Omega_{d}^{\prime}=\frac{2\pi \delta^2}{3H^2R^{2}_{E}}\left[-R_{E}\frac{\dot{H}}{H}-HR_{E}+\frac{1}{HR_{E}}-\frac{\dot{H}}{H^2}\right].
	    	\label{eq:3.6}
	    \end{align}
	    By adding $\Omega_{d}$ to \hyperref[eq:3.2]{Eq.~\ref*{eq:3.2}}, the quadratic equation in $HR_E$ \cite{Saha2026} is obtained.
	    \begin{align}
	    	(HR_{E})^2-\left(\frac{2\pi \delta^2}{3\Omega_{d}}\right)HR_{E}-\frac{\pi 
	    	\delta^2}{3\Omega_{d}}=0.
	    	\label{eq:3.7}
	    \end{align}
	   As derived in \cite{Saha2026}, we get
	    \begin{align}
	    	HR_{E}=\frac{\pi \delta^2}{3\Omega_{d}}\left(1+\sqrt{1+\frac{3\Omega_{d}}{\pi \delta^2}}\right)
	    	\label{eq:3.8}
	    \end{align}
	    For a flat FRW universe made up of pressure-less DM and VHDE, the first Friedmann equation is
	    \begin{align}
	    	H^2=\frac{8\pi}{3}\left(\rho_{m}+\rho_{d}\right),
	    	\label{eq:3.9}
	    \end{align}
	    the above equation can be written as 
	    \begin{align}
	    	\Omega_{m}+\Omega_{d}=1
	    	\label{eq:3.10}.
	    \end{align}
	    The dimensionless density parameters for DM and DE are defined as
	    \begin{align}
	    	\Omega_{m}=\frac{\rho_{m}}{3M^2_{p}H^2}, ~~~\quad \Omega_{d}=\frac{\rho_{d}}{3M^2_{p}H^2} 
	    	\label{eq:3.11}.
	    \end{align}
	    For pressure-less dust and DE, the conservation laws are
	    \begin{align}
	    	\dot{\rho_{m}}+3H\rho_{m}=0
	    	\label{eq:3.12}.
	    \end{align}
	    
	    \begin{align}
	    	\dot{\rho_{d}}+3H\left(1+\omega_{d}\right)\rho_{d}=0
	    	\label{eq:3.13}.
	    \end{align}
	   	Taking the time derivative of both side of the Friedman \hyperref[eq:3.9]{Eq.~\ref*{eq:3.9}} and using \hyperref[eq:3.10]{Eqs.~\ref*{eq:3.10}}, \ref{eq:3.12} and \ref{eq:3.13}, we can obtain
	    \begin{align}
	    	\frac{\dot{H}}{H^2}=-\frac{3}{2}\left(1+\omega_{d}\Omega_{d}\right).
	    	\label{eq:3.14}
	    \end{align}
	    The following expression is obtained \cite{Saha2026} by combining the Friedmann equation with \hyperref[eq:3.1]{Eq.~\ref{eq:3.1}}.
	    \begin{align}
	    	\frac{\Omega_{d}^{\prime}}{\Omega_{d}\left(1-\Omega_{d}\right)}=\frac{\frac{6\Omega_{d}}{\pi \delta^2}+\left(1+\sqrt{1+\frac{3\Omega_{d}}{\pi \delta^2}}\right)}{\left(2-\Omega_{d}\right)\left(1+\sqrt{1+\frac{3\Omega_{d}}{\pi \delta^2}}\right)-\frac{\frac{3\Omega_{d}}{\pi \delta^2}\left(1-\Omega_{d}\right)}{\sqrt{1+\frac{3\Omega_{d}}{\pi \delta^2}}}}.
	    	\label{eq:3.15}
	    \end{align}
	    Moreover, multiplying both sides of \hyperref[eq:3.15]{Eq.~\ref{eq:3.15}} by $-1/3$ yields the EoS parameter of VHDE \cite{Saha2026}.
	    \begin{align}
	    	\omega_{d}&=-\frac{\Omega_{d}^{\prime}}{3\Omega_{d}\left(1-\Omega_{d}\right)}
	    	\label{eq:3.16}\\
	    	&=-\frac{1}{3}\left[\frac{\frac{6\Omega_{d}}{\pi \delta^2}+\left(1+\sqrt{1+\frac{3\Omega_{d}}{\pi \delta^2}}\right)}{\left(2-\Omega_{d}\right)\left(1+\sqrt{1+\frac{3\Omega_{d}}{\pi \delta^2}}\right)-\frac{\frac{3\Omega_{d}}{\pi \delta^2}\left(1-\Omega_{d}\right)}{\sqrt{1+\frac{3\Omega_{d}}{\pi \delta^2}}}}\right].
	    	\label{eq:3.17}
	    \end{align}
	    Additionally, using \hyperref[eq:3.17]{Eq.~\ref{eq:3.17}}, the deceleration parameter for VHDE can be expressed as \cite{Saha2026}
	    \begin{align}
	    	q&=\frac{1}{2}\left(1+3\omega_{d}\Omega_{d}\right)
	    	\label{eq:3.18}\\
	    	&=\frac{1}{2}-\frac{\Omega_{d}\sqrt{1+\frac{3\Omega_{d}}{\pi \delta^2}}\left[\left(1+\frac{3\Omega_{d}}{\pi \delta^2}\right)^{\frac{3}{2}}+\left(1+\frac{9\Omega_{d}}{2\pi \delta^2}\right)\right]}{\left(1+\sqrt{1+\frac{3\Omega_{d}}{\pi \delta^2}}\right)\left[\frac{3\Omega_{d}}{\pi \delta^2}+\left(2-\Omega_{d}\right)\left(1+\sqrt{1+\frac{3\Omega_{d}}{\pi \delta^2}}\right)\right]}.
	    	\label{eq:3.19}
	    \end{align}
	     Differentiating \hyperref[eq:3.17]{Eq.~\ref{eq:3.17}} with respect to cosmic time, we obtain
	    \begin{align}
	    	\dot{\omega_{d}}=\frac{\left[
	    		\begin{aligned}
	    			&
	    			\left(1+\sqrt{1+\frac{3\Omega_d}{\pi\delta^{2}}}\right)
	    			\left(
	    			\frac{12}{\pi\delta^{2}}
	    			+
	    			\frac{3}{\pi\delta^{2}
	    				\sqrt{1+\frac{3\Omega_d}{\pi\delta^{2}}}}
	    			-\frac{3\Omega_d}
	    			{2\pi\delta^{2}
	    				\sqrt{1+\frac{3\Omega_d}{\pi\delta^{2}}}}
	    			+
	    			1+\sqrt{1+\frac{3\Omega_d}{\pi\delta^{2}}}
	    			\right)
	    			\\[0.2cm]
	    			&
	    			-\frac{18\Omega_d(1-\Omega_d)}
	    			{\pi^{2}\delta^{4}
	    				\sqrt{1+\frac{3\Omega_d}{\pi\delta^{2}}}}
	    			-\frac{9\Omega_d(1-\Omega_d)}
	    			{\pi^{2}\delta^{4}
	    				\left(1+\frac{3\Omega_d}{\pi\delta^{2}}\right)}
	    			-\frac{27\Omega_d^2}
	    			{\pi^{2}\delta^{4}
	    				\sqrt{1+\frac{3\Omega_d}{\pi\delta^{2}}}}
	    			-\frac{27\Omega_d^{2}(1-\Omega_d)}
	    			{\pi^{3}\delta^{6}
	    				\left(1+\frac{3\Omega_d}{\pi\delta^{2}}\right)^{3/2}}
	    			\\[0.2cm]
	    			&
	    			-\frac{9\Omega_d(1-\Omega_d)}
	    			{2\pi^{2}\delta^{4}
	    				\left(1+\frac{3\Omega_d}{\pi\delta^{2}}\right)^{3/2}}
	    			-\frac{9\Omega_d}
	    			{2\pi\delta^{2}}
	    		\end{aligned}\right]}
	    	{\left[
	    		{\left(2-\Omega_{d}\right)\left(1+\sqrt{1+\frac{3\Omega_{d}}{\pi \delta^2}}\right)-\frac{\frac{3\Omega_{d}}{\pi \delta^2}\left(1-\Omega_{d}\right)}{\sqrt{1+\frac{3\Omega_{d}}{\pi \delta^2}}}}\right]^2}.
	    		\label{eq:3.20}
	    \end{align}
	    
\section{Geometrical Diagnostic}
\label{sec:4}
\subsection{Statefinder Diagnostic}
\label{sec:4a}
	     The statefinder diagnostic is specified by the parameters $\left\{r,s\right\}$, as
	     \begin{align}
	     	r&=\frac{\dddot{a}}{aH^3}= 1+3\frac{\dot H}{H^2}+\frac{\ddot H}{H^3},
	     	\label{eq:3.21}\\
	     	s&=\frac{r-1}{3\left(q-1/2\right)},
	     	\label{eq:3.22}
	     \end{align}
	   Differentiating both sides of \hyperref[eq:3.14]{Eq.~\ref{eq:3.14}} with respect to cosmic time and using \hyperref[eq:3.21]{Eq.~\ref{eq:3.21}} will yield the statefinder parameter $r$ for VHDE.
	   \begin{align}
	   	r&=1-\frac{9}{2}\left(1+\Omega_d\omega_d\right)+\frac{9}{2}\left(1+\Omega_d\omega_d\right)^{2}
	   	-\frac{3}{2H}\left(\Omega_d\dot{\omega_d}
	   	+\omega_d\dot{\Omega}_d\right)
	   		\label{eq:3.23},
	   \end{align} 
	    Using \hyperref[eq:3.16]{Eqs.~\ref*{eq:3.16}} and \hyperref[eq:3.20]{\ref*{eq:3.20}}, the relationship above may be expressed as
	    \begin{align}
	    	r
	    	&=1-\frac{3\Omega_d'}{2(1-\Omega_d)}
	    	\left(
	    	1-\frac{\Omega_d'}{3(1-\Omega_d)}
	    	\right)
	    	\nonumber\\
	    	&+\frac{\Omega_d'}{2}\frac{\left[
	    		\begin{aligned}
	    			&
	    			\left(1+\sqrt{1+\frac{3\Omega_d}{\pi\delta^2}}\right)
	    			\left(
	    			\frac{24\Omega_d}{\pi\delta^2}
	    			+2\left(1+\sqrt{1+\frac{3\Omega_d}{\pi\delta^2}}\right)
	    			-\frac{6\Omega_d^2}{\pi\delta^2}
	    			+\frac{3\Omega_d^2}{2\pi\delta^2\sqrt{1+\frac{3\Omega_d}{\pi\delta^2}}}
	    			\right)
	    			\\[0.2cm]
	    			&
	    			-\frac{
	    				9\Omega_d^2(1-\Omega_d)
	    				\left(
	    				1+2\sqrt{1+\frac{3\Omega_d}{\pi\delta^2}}
	    				\right)}
	    			{2\pi^2\delta^4
	    				\left({1+\frac{3\Omega_d}{\pi\delta^2}}\right)^{3/2}}-\frac{
	    				9\Omega_d^2(4-\Omega_d)}
	    			{\pi^2\delta^4
	    				\sqrt{1+\frac{3\Omega_d}{\pi\delta^2}}}-\frac{
	    				27\Omega_d^3(1-\Omega_d)}
	    			{\pi^3\delta^6
	    				\left(
	    				1+\frac{3\Omega_d}{\pi\delta^2}
	    				\right)^{3/2}}-\frac{9\Omega_d^2}{\pi\delta^2}
	    		\end{aligned}
	    	\right]}{\left[
	    	{\left(2-\Omega_{d}\right)\left(1+\sqrt{1+\frac{3\Omega_{d}}{\pi \delta^2}}\right)-\frac{\frac{3\Omega_{d}}{\pi \delta^2}\left(1-\Omega_{d}\right)}{\sqrt{1+\frac{3\Omega_{d}}{\pi \delta^2}}}}\right]^2}
	    	\label{eq:3.24}.
	    \end{align}
	    
	 \begin{align}
	   s=\frac{r-1}{3\left(q-1/2\right)}
	   \label{eq:3.25}. 
	\end{align}
	where $r$ and $q$ are given by \hyperref[eq:3.24]{Eqs.\ref*{eq:3.24}} and
	\hyperref[eq:3.19]{\ref*{eq:3.19}}, respectively.\\
	
\begin{figure}[!htbp]
		\centering
		\includegraphics[width=0.8\textwidth]{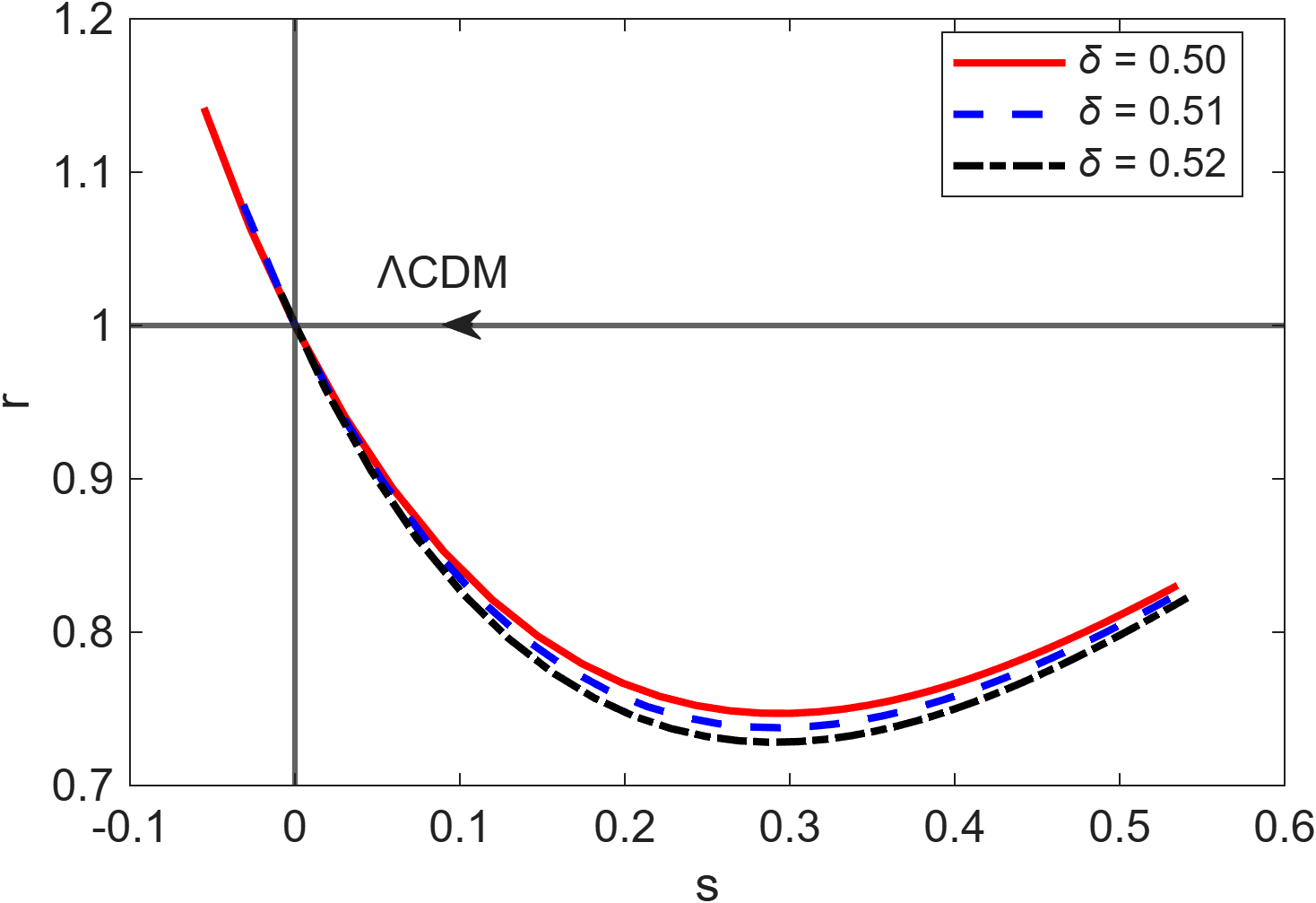}
		\caption{The evolutionary paths in the $s$--$r$ plane for various values of the model parameter $\delta$ in the VHDE model without interaction. The standard $\Lambda${CDM} model is associated with the fixed point $(r,s)=(1,0)$.}
		\label{fig:sr plane}
	\end{figure}

	The evolutionary trajectories of the non-interacting VHDE model in the $s$--$r$ plane are shown in \hyperref[fig:sr plane]{Fig.~\ref*{fig:sr plane}}. We examine three model parameter values, $\delta=0.50, 0.51$, and $0.52$, for which $\frac{\pi}{3}\delta^{2}\simeq 0.272-0.327$ \cite{Halder2026}. The standard $\Lambda$CDM model is associated with the fixed point $(r,s)=(1,0)$ All trajectories pass through this fixed point, indicating that the present evolution of the VHDE model is consistent with the $\Lambda$CDM scenario. Away from the fixed point, the trajectories deviate from the $\Lambda$CDM model, demonstrating the distinct dynamical behavior of the VHDE model. Moreover, increasing $\delta$ from 0.50 to 0.52 slightly shifts the trajectories toward lower values of $r$, while the overall evolutionary pattern remains nearly unchanged.This indicates that the parameter $\delta$ has a mild influence on the geometrical evolution of the model, whereas the statefinder diagnostic can be used to differentiate the VHDE model from the conventional $\Lambda$CDM model.
	
	\begin{figure}[!htbp]
		\centering
		\includegraphics[width=0.8\textwidth]{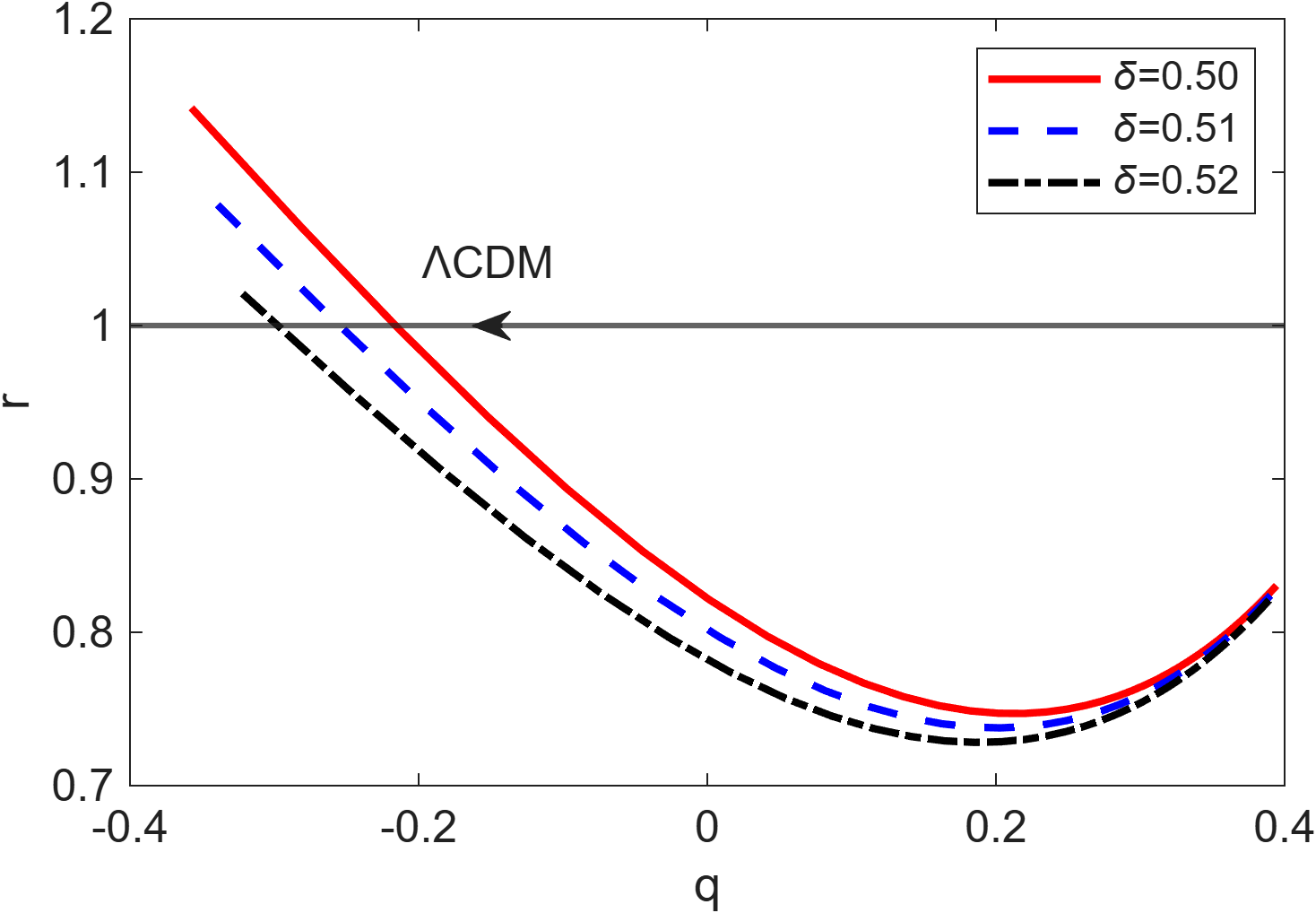}
		\caption{The evolutionary paths in the $q$--$r$ plane for the interaction-free VHDE model. The Standard Cold Dark Matter (SCDM) model, which describes the matter-dominated Universe, is represented by the fixed point $(r,q)=(1,0.5)$, whereas the de Sitter (dS) expansion is represented by the fixed point $(r,q)=(1,-1)$.}
		\label{fig:qr plane}
	\end{figure}
	\begin{figure}[!htbp]
		\centering
		\includegraphics[width=0.8\textwidth]{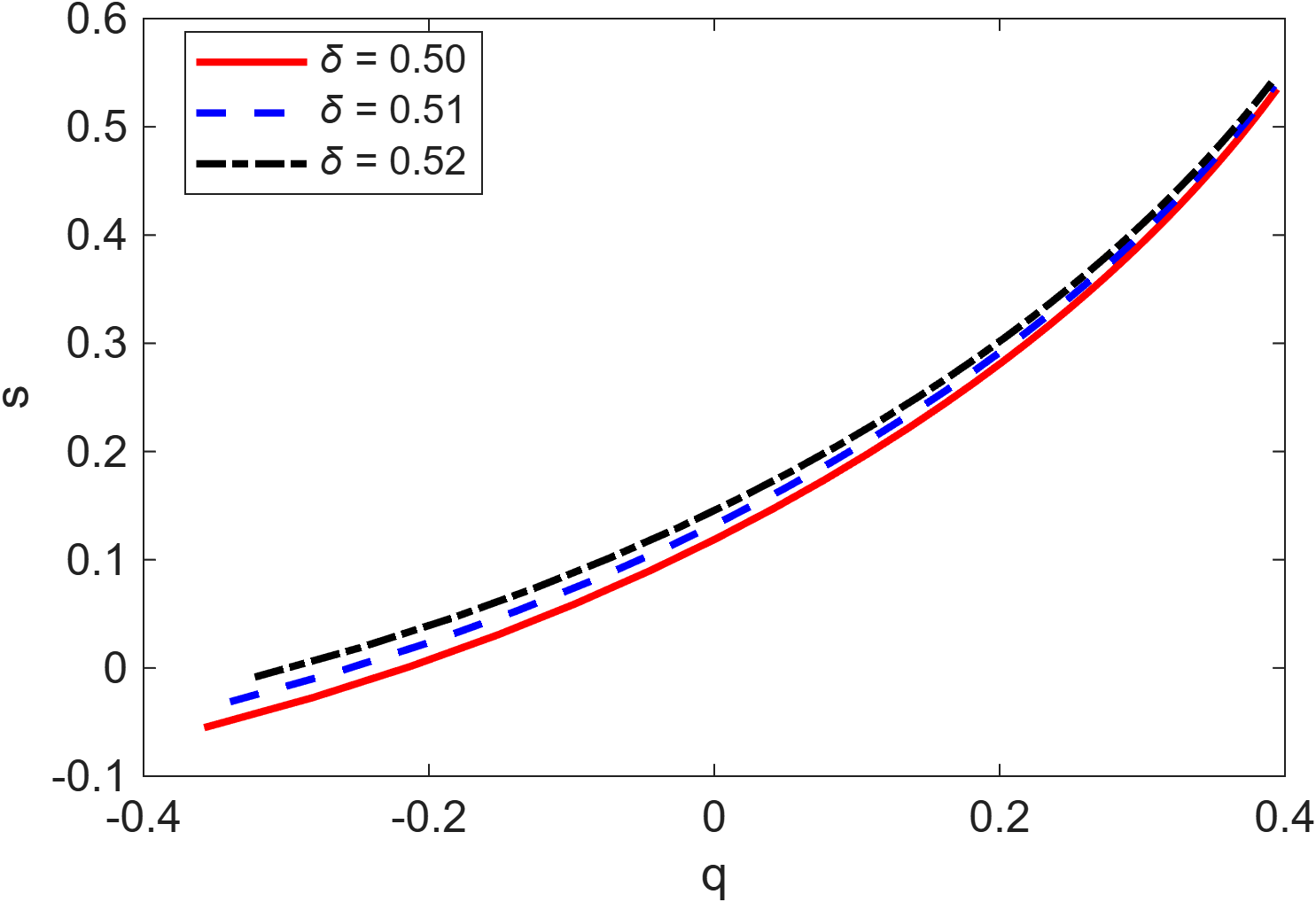}
		\caption{The evolutionary paths for the VHDE model without interaction in the $q$--$s$ plane. The typical $\Lambda$CDM cosmology is represented by the fixed point $(q,s)=(0,0)$.}
		\label{fig:qs plane}
	\end{figure}
		\hyperref[fig:qr plane]{Fig.~\ref{fig:qr plane}} displays the evolutionary trajectory of the VHDE model  for various values of the model parameter $\delta$ in the $q$--$r$ plane. The horizontal line at $r=1$ symbolizes the $\Lambda$CDM model and separates the $q$--$r$ plane into two areas. The higher region ($r>1$) is typically connected with Chaplygin gas models \cite{Alam2003, Gorini2003}, while the lower portion ($r<1$) corresponds to quintessence models \cite{Zimdahl2004, X.Zhang2005}. Throughout cosmic evolution, evolutionary trajectories have been seen to exhibit smooth behavior. As $\delta$ increases from $0.50$ to $0.52$, the trajectories move slightly towards lower values of $r$, but retaining virtually the same evolutionary pattern. The trajectories initially evolve in the region of the $\Lambda$CDM point $(q,r)=(0,1)$ and then go towards lower values of $r$, reaching a minimum before growing again later in evolution. This behavior suggests that the parameter $\delta$ has a modest influence on the geometrical evolution of the model. The evolutionary trajectories evolve from the vicinity of the SCDM point, which corresponds to the matter-dominated Universe $(r,q)=(1,0.5)$ in the past, and eventually move toward another late-time point that remains away from the de Sitter fixed point $(r,q)=(1,-1)$. The $q$--$r$ statefinder diagnostic is a useful tool to identify the VHDE model from the normal $\Lambda$CDM framework.
	
		For the VHDE model, we have also presented the evolutionary paths of the statefinder in the $q$--$s$ plane without interaction in \hyperref[fig:qs plane]{Fig.~\ref*{fig:qs plane}}, which is another superb dark energy study. The $\Lambda$CDM model corresponds to the fixed point $(s,q)=(0,0)$ in the $q$--$s$ plane. It is observed that the evolutionary trajectories do not originate from the $\Lambda$CDM fixed point. As the Universe evolves, the parameter $q$ shifts from negative to positive values, whereas the Statefinder parameter $s$ rises monotonically, resulting in a smooth and continuous evolution. The trajectories are similar throughout the evolution, demonstrating that varying values of the model parameter $\delta$ do not appreciably alter the qualitative behavior of the model. Furthermore, increasing $\delta$  from 0.50 to 0.52 shifts the trajectories slightly toward higher values of s, whereas the overall evolutionary pattern remains nearly unchanged. Therefore, the $q$--$s$ diagnostic indicates that the changing of the model parameter $\delta$ has only a little impact on the geometrical evolution of the VHDE model. The current Statefinder parameter values are close to the $\Lambda$CDM fixed point, but do not perfectly match it, indicating a minor divergence from the standard cosmological model.
	
      \subsection{\boldmath$Om$ Diagnostic}
	    \label{sec:4b}
	    $Om$ is a geometrical diagnostic that combines the Hubble parameter with redshift. It can distinguish between $\Lambda${CDM} and a dynamical dark energy model both with and without regard to matter density. Dark energy is a cosmological constant $\left(\Lambda\text{CDM}\right)$, as indicated by the constant behavior of $Om(z)$ with regard to $z$. The positive slope of $Om(z)$ indicates that dark energy is phantom $\left(\omega<{-1}\right)$, whereas the negative slope indicates that dark energy acts as quintessence $\left(\omega>{-1}\right)$. According to Sahni et al. \cite{Sahni2008}, the ${Om}$ diagnostic for a spatially flat Universe is defined in terms of the dimensionless Hubble parameter, $E(z)=H(z)/H_0$, as
	    
	    \begin{align}
	    	Om(z)=\frac{E^2(z)-1}{(1+z)^3-1}.
	    	\label{eq:4.6}
	    \end{align}
	    where $E(z)$ signifies the dimensionless Hubble parameter, with $H(z)$ and $H_0$ denoting the Hubble parameter and its present value, respectively, and $z$ denotes the redshift.
	    
	   For the VHDE model, the dimensionless Hubble parameter can be written in terms of the present-day matter density parameter and the dark energy density parameter as
	   
	   \begin{align}
	   	E^2(z)=\frac{\Omega_{m0}(1+z)^3}{1-\Omega_d(z)}.
	   	\label{eq:4.7}
	   \end{align}
	 Using \hyperref[eq:4.7]{Eq.~\ref*{eq:4.7}} in \hyperref[eq:4.6]{Eq.~\ref*{eq:4.6}}, the $Om(z)$ diagnostic for the VHDE model takes the form
	   
	   \begin{align}
	   	Om(z)=
	   	\frac{\dfrac{\Omega_{m0}(1+z)^3}{1-\Omega_d(z)}-1}
	   	{(1+z)^3-1}.
	   	\label{eq:4.8}
	   \end{align}
	  For comparison, consider a dark energy component described by a constant equation-of-state parameter, $\omega=\mathrm{const}$. In this case, the dimensionless Hubble parameter is given by \cite{Shahalam2015}
	   \begin{align}
	   	E(z)^2 = \frac{H^2(z)}{H^2_0}=\Omega_{m0}\left(1+z\right)^3+\left(1-\Omega_{m0}\right)\left(1+z\right)^{3(1+\omega)}
	   	\label{eq:4.9},
	   \end{align}
	and the corresponding $Om(z)$ diagnostic becomes
	   \begin{align}
	   	Om(z)= \Omega_{m0}+\left(1-\Omega_{m0}\right)\frac{\left(1+z\right)^{3(1+\omega)}-1}{\left(1+z\right)^3-1}.
	   	\label{eq:4.10}
	   \end{align} 
which show that $Om(z)= \Omega_{m0}$ for $\Lambda${CDM}, whereas $Om(z)>\Omega_{m0}$ for quintessence $\left(\omega>{-1}\right)$ and $Om(z)<\Omega_{m0}$ for phantom $\left(\omega<{-1}\right)$ model. We therefore conclude that:  $Om(z)-\Omega_{m0}=0$ iff DE is a cosmological constant. In other words, the $Om$ diagnostic gives us a null test for the cosmological constant. 
	    \begin{figure}[H]
	\centering
	\includegraphics[width=0.8\textwidth]{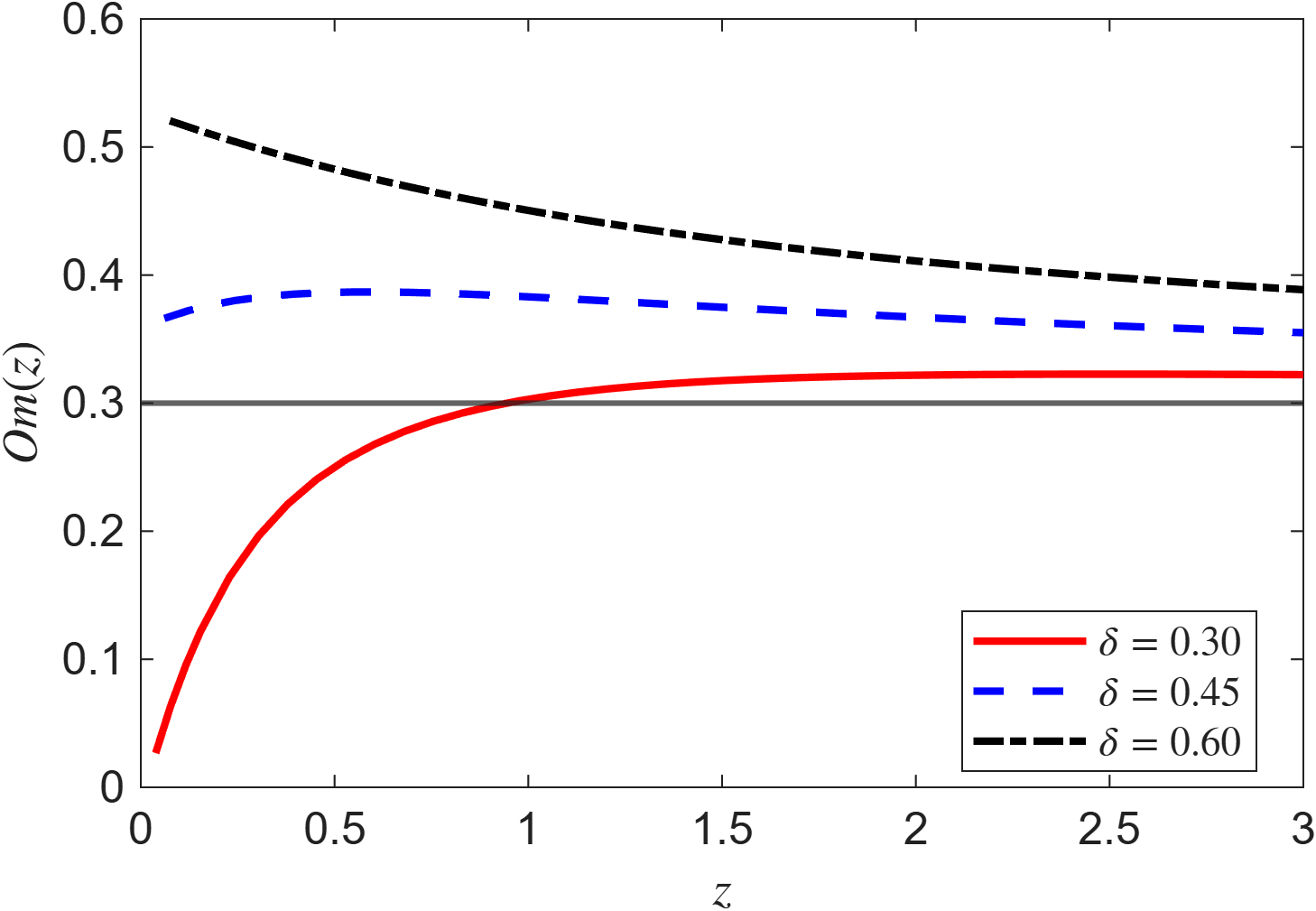}
	\caption{Evolution of the $Om$ diagnostic with redshift $z$ for different values of the model parameter $\delta$.}
	\label{fig:Om_z plane}
\end{figure} 
	    
\section{Conclusions}
\label{sec:5}
In this study, we investigate the Viaggiu holographic dark energy (VHDE) model with the future event horizon as the infrared (IR) cutoff in a spatially flat FRW Universe without interaction, by considering different values of the model parameter $\delta$. The main objective is to explore the cosmological evolution of the VHDE model and compare its dynamical behavior with that of the standard $\Lambda$CDM model using the statefinder diagnostic. The resulting trajectories in the $s$--$r$, $q$--$r$, and $q$--$s$ planes provide complementary information about the dynamical behavior of the model and its relation to the standard $\Lambda${CDM} model. The $s$--$r$ trajectories pass through the $\Lambda$CDM fixed point $(r,s)=(1,0)$ and subsequently depart from it, showing that the VHDE model can reproduce the $\Lambda$CDM state at a particular stage while exhibiting different geometrical evolution away from this point. The three trajectories remain near to each other, and the change in $\delta$ causes just a minor displacement, especially in the $r$ direction. The $q$--$r$ plane further distinguishes the VHDE and $\Lambda$CDM scenarios. After crossing the reference line $r=1$, the trajectories reach the region $r<1$, where $r$ drops to a minimum before climbing again. The trajectories for different $\delta$ values indicate a minor difference, although their overall forms are virtually identical. The parameter $\delta$ changes the quantitative location of the trajectories but does not appreciably affect their overall geometrical progression. In the $q$--$s$ plane, the trajectories exhibit a smooth and continuous evolution, with $q$ varying from negative to positive values while $s$ increases monotonically. The curves corresponding to the three chosen values of $\delta$ remain close throughout the evolution, with a small upward shift in $s$ as $\delta$ increases. The trajectories also remain near, but do not exactly coincide with, the $\Lambda$CDM fixed point $(q,s)=(0,0)$ in the relevant region of the evolution.

  The statefinder study demonstrates that the VHDE model exhibits a behavior near to the typical $\Lambda$CDM cosmology around the present epoch, while the relevant statefinder parameters do not overlap perfectly with the $\Lambda$CDM fixed points. The trajectories for different values of $\delta$ remain very close to each other, showing that small changes in $\delta$ have only a limited effect on the overall evolution of the model. Overall, the VHDE model shows a close connection with $\Lambda$CDM during some stages of cosmic evolution, while its trajectories also show a different geometrical behavior at other stages.

 	    \section{Acknowledgment}
	   The Department of Mathematics at Aligarh Muslim University (AMU) in Aligarh, India, provided the facilities and academic assistance needed for this research work, for which the authors are thankful. The authors would also like to thank the reviewer for his helpful remarks and suggestions, which improved the manuscript's quality and presentation.


\begin{thebibliography}{99}
	
		\bibitem{Riess1998}
		\href{https://doi.org/10.1086/300499}
		{A.G. Riess, et al., (Supernova Search Team), Astron. J. 116 (1998) 1009.}
		
		\bibitem{Perlmutter1999}
		\href{https://doi.org/10.1086/307221}
		{S. Perlmutter, et al., (Supernova Cosmology Project), Astrophys. J. 517 (1999) 565.}
		
		\bibitem{deBernardis2000}
		\href{https://doi.org/10.1038/35010035}
		{P. de Bernardis, et al., Nature \textbf{404} (2000) 955--959.}
		
		\bibitem{Percival2001}
		\href{https://doi.org/10.1046/j.1365-8711.2001.04827.x}
		{W.J. Percival, et al., (2dFGRS), Mon. Not. R. Astron. Soc. 327 (2001) 1297.}
		
		\bibitem{Aghanim2020}
		\href{https://doi.org/10.1051/0004-6361/201833910}
		{N. Aghanim, Y. Akrami, M. Ashdown, et al., Astron. Astrophys. 641 (2020) A6.}
		\href{https://doi.org/10.1051/0004-6361/201833910}
		{[Erratum: Astron. Astrophys. 652, C4 (2021)].}
		
		\bibitem{Bahcall1999}
	\href{https://doi.org/10.1126/science.284.5419.1481}
	{N. Bahcall, J.P. Ostriker, S. Perlmutter, P. Steinhardt, Science 284 (1999) 1481.}
		
		\bibitem{Weinberg1989}
		\href{https://doi.org/10.1103/RevModPhys.61.1}
		{S. Weinberg, Rev. Mod. Phys. 61 (1989) 1.}
		
		\bibitem{Steinhardt1999}
		\href{https://doi.org/10.1103/PhysRevD.59.123504}
		{P.J. Steinhardt, L. Wang, I. Zlatev, Phys. Rev. D 59 (1999) 123504.}
		
		\bibitem{Peebles2003}
		\href{https://doi.org/10.1103/RevModPhys.75.559}
		{P.J.E. Peebles, B. Ratra, Rev. Mod. Phys. 75 (2003) 559.}
		
		\bibitem{Padmanabhan2003}
		\href{https://doi.org/10.1016/S0370-1573(03)00120-0}
		{T. Padmanabhan, Phys. Rep. 380 (2003) 235.}
		
		\bibitem{Verde2019}
		\href{https://doi.org/10.1038/s41550-019-0902-0}
		{L. Verde, T. Treu, A.G. Riess, Nat. Astron. 3 (2019) 891.}
		
		\bibitem{Riess2019}
		\href{https://doi.org/10.1038/s42254-019-0137-0}
		{A.G. Riess, Nat. Rev. Phys. 2 (2019) 10.}
		
		\bibitem{DiValentino2021}
		\href{https://doi.org/10.1016/j.astropartphys.2021.102604}
		{E. Di Valentino, et al., Astropart. Phys. 131 (2021) 102604.}
		
		\bibitem{Riess2022}
		\href{https://doi.org/10.3847/2041-8213/ac5c5b}
		{A.G. Riess, W.-L. Yuan, L.M. Macri, et al., Astrophys. J. Lett. 934 (2022) L7.}
		
		\bibitem{Perivolaropoulos2022}
		\href{https://doi.org/10.1016/j.newar.2022.101659}
		{L. Perivolaropoulos, F. Skara, New Astron. Rev. 95 (2022) 101659.}
		
		\bibitem{Mavromatos2022}
		\href{https://doi.org/10.1142/9789811258251_0156}
		{N.E. Mavromatos, The Fifteenth Marcel Grossmann Meeting (2022) 1114.}
		
		\bibitem{Copeland2006}
		\href{https://doi.org/10.1142/S021827180600942X}
		{E.J. Copeland, M. Sami, S. Tsujikawa, Int. J. Mod. Phys. D 15 (2006) 1753.}
		
		\bibitem{Frieman2008}
		\href{https://doi.org/10.1146/annurev.astro.46.060407.145243}
		{J. Frieman, M. Turner, D. Huterer, Ann. Rev. Astron. Astrophys. 46 (2008) 385.}
		
	\bibitem{Caldwell2009}
	\href{https://doi.org/10.1146/annurev-nucl-010709-151330}
	{R.R. Caldwell, M. Kamionkowski, Ann. Rev. Nucl. Part. Sci. 59 (2009) 397.}
		
		\bibitem{Silvestri2009}
		\href{https://doi.org/10.1088/0034-4885/72/9/096901}
		{A. Silvestri, M. Trodden, Rep. Prog. Phys. 72 (2009) 096901.}
		
		\bibitem{Li2011}
		\href{https://doi.org/10.1088/0253-6102/56/3/24}
		{M. Li, X.D. Li, S. Wang and Y. Wang,
			Commun. Theor. Phys. 56 (2011) 525.}
		
		\bibitem{tHooft1993}
		\href{https://arxiv.org/abs/gr-qc/9310026}
		{G. 't Hooft, arXiv:gr-qc/9310026.}
		
		\bibitem{Susskind1995}
		\href{https://doi.org/10.1063/1.531249}
		{L. Susskind, J. Math. Phys. 36 (1995) 6377.}
		
		\bibitem{Maldacena1999}
		\href{https://doi.org/10.1023/A:1026654312961}
		{J.M. Maldacena, Int. J. Theor. Phys. 38 (1999) 1113.}
		
		\bibitem{Li2004}
		\href{https://doi.org/10.1016/j.physletb.2004.10.014}
		{M. Li, Phys. Lett. B 603 (2004) 1.}
		
		\bibitem{Akrami2021}
		\href{https://doi.org/10.1007/978-3-030-83715-0}
		{E.N. Saridakis, et al.,
			Modified Gravity and Cosmology: An Update by the CANTATA Network,
			Springer (2021).}
		
		\bibitem{Tsallis1988}
		\href{https://doi.org/10.1007/BF01016429}
		{C. Tsallis, J. Stat. Phys. 52 (1988) 479.}
		
		\bibitem{Kaniadakis2002}
		\href{https://doi.org/10.1103/PhysRevE.66.056125}
		{G. Kaniadakis, Phys. Rev. E 66 (2002) 056125.}
		
		\bibitem{Kaniadakis2005}
		\href{https://doi.org/10.1103/PhysRevE.72.036108}
		{G. Kaniadakis, Phys. Rev. E 72 (2005) 036108.}
		
		\bibitem{Das2008}
		\href{https://doi.org/10.1103/PhysRevD.77.064013}
		{S. Das, S. Shankarnarayanan, S. Sur, Phys. Rev. D 77 (2008) 064013.}
		
		\bibitem{Radicella2010}
		\href{https://doi.org/10.1016/j.physletb.2010.06.019}
		{N. Radicella, D. Pavón, Phys. Lett. B 691 (2010) 121.}
		
		\bibitem{Barrow2020}
		\href{https://doi.org/10.1016/j.physletb.2020.135643}
		{J.D. Barrow, Phys. Lett. B 808 (2020) 135643.}
		
		\bibitem{Saridakis2018}
		\href{https://doi.org/10.1088/1475-7516/2018/12/012}
		{E.N. Saridakis, K. Bamba, R. Myrzakulov, F.K. Anagnostopoulos,
			J. Cosmol. Astropart. Phys. 12 (2018) 012.}
		
		\bibitem{Sadri2019}
		\href{https://doi.org/10.1140/epjc/s10052-019-7263-9}
		{E. Sadri, Eur. Phys. J. C 79 (2019) 762.}
		
		\bibitem{Drepanou2022}
		\href{https://doi.org/10.1140/epjc/s10052-022-10415-9}
		{N. Drepanou, A. Lymperis, E.N. Saridakis, K. Yesmakhanova,
			Eur. Phys. J. C 82 (2022) 449.}
		
		\bibitem{Hernandez2022}
		\href{https://doi.org/10.1093/mnras/stac255}
		{A. Hernández-Almada, et al., Mon. Not. R. Astron. Soc. 511 (2022) 4147.}
		
		\bibitem{Luciano2025a}
		\href{https://doi.org/10.1140/epjc/s10052-025-15122-9}
		{G.G. Luciano, A. Paliathanasis, Eur. Phys. J. C 85 (2025) 1384.}
		
		\bibitem{Telali2022}
		\href{https://doi.org/10.1140/epjc/s10052-022-10411-z}
		{E.C. Telali, E.N. Saridakis, Eur. Phys. J. C 82 (2022) 466.}
		
		\bibitem{Saridakis2020}
		\href{https://doi.org/10.1103/PhysRevD.102.123525}
		{E.N. Saridakis, Phys. Rev. D 102 (2020) 123525.}
		
		\bibitem{Moradpour2018}
		\href{https://doi.org/10.1140/epjc/s10052-018-6309-8}
		{H. Moradpour, et al., Eur. Phys. J. C 78 (2018) 829.}
		
		\bibitem{Jahromi2018}
		\href{https://doi.org/10.1016/j.physletb.2018.02.052}
		{A.S. Jahromi, et al., Phys. Lett. B 780 (2018) 21.}
		
		\bibitem{Luciano2026}
		\href{https://doi.org/10.1016/j.physletb.2026.140154}
		{G.G. Luciano, A. Paliathanasis, G. Leon, A. Sheykhi and M. Motaghi,
			Phys. Lett. B 873 (2026) 140154.}
		
		\bibitem{Wang2017}
		\href{https://doi.org/10.1016/j.physrep.2017.06.003}
		{S. Wang, Y. Wang and M. Li,
			Phys. Rept. 696 (2017) 1.}
		
		\bibitem{Nojiri2024}
		\href{https://doi.org/10.1103/PhysRevD.109.043532}
		{S. Nojiri, S.D. Odintsov and T. Paul,
			Phys. Rev. D 109 (2024) 043532.}
		
		\bibitem{sNojiri2024}
		\href{https://doi.org/10.3390/universe10090352}
		{S. Nojiri, S.D. Odintsov and T. Paul,
			Universe 10 (2024) 352.}
		
		\bibitem{Odintsov2025}
		\href{https://doi.org/10.1103/PhysRevD.111.043544}
		{S.D. Odintsov, T. Paul and S. Sengupta,
			Phys. Rev. D 111 (2025) 043544.}
		
		\bibitem{Luciano2025}
		\href{https://doi.org/10.1016/j.physletb.2025.139954}
		{G.G. Luciano and A. Paliathanasis,
			Phys. Lett. B 870 (2025) 139954.}
		
		\bibitem{Luciano2004}
		\href{https://arxiv.org/abs/2602.20004}
		{G.G. Luciano and E.N. Saridakis,
			arXiv:2602.20004 [gr-qc].}
		
		\bibitem{Leizerovich}
		\href{https://doi.org/10.1016/j.dark.2026.102333}
		{M. Leizerovich, S.J. Landau, G.G. Luciano,
			A. Papatriantafyllou and E.N. Saridakis,
			Phys. Dark Universe 52 (2026) 102333.}
		
		\bibitem{Sahni2003}
		\href{https://doi.org/10.1134/1.1574831}
		{V. Sahni, T.D. Saini, A.A. Starobinsky and U. Alam,
			J. Exp. Theor. Phys. Lett. 77 (2003) 201.}
		
		\bibitem{Zhang2005}
		\href{https://doi.org/10.1142/S0218271805007243}
		{X. Zhang,
			Int. J. Mod. Phys. D 14 (2005) 1597.}
		
		\bibitem{Srivastava2020}
		\href{https://doi.org/10.1142/S0217751X2050027X}
		{S. Srivastava, V.C. Dubey and U.K. Sharma,
			Int. J. Mod. Phys. A 35 (2020) 2050027.}
		
		\bibitem{Sharma2020}
		\href{https://doi.org/10.1142/S0217732320503186}
		{U.K. Sharma and S. Srivastava,
			Mod. Phys. Lett. A 35 (2020) 2050318.}
		
	
	\bibitem{Srivastava:2020sbp}
	\href{https://doi:10.1016/j.newast.2020.101380}
	V. Srivastava and U. K. Sharma,
	New Astron. 78 101380 (2020)
	
	\bibitem{Sharma:2020mmn}
		\href{https://doi:10.1016/j.newast.2020.101419}
	U. K. Sharma and V. C. Dubey,
	New Astron. \textbf{80}, 101419 (2020)

	
		
		\bibitem{Viaggiu2014}
		\href{https://doi.org/10.1142/S0217732314500916}
		{S. Viaggiu,
			Mod. Phys. Lett. A 29 (2014) 1450091.}
		
		\bibitem{Viaggiu2015}
		\href{https://doi.org/10.1007/s10714-015-1928-y}
		{S. Viaggiu,
			Gen. Relativ. Gravit. 47 (2015) 86.}
\bibitem{Saha2026}
\href{https://doi.org/10.1016/j.nuclphysb.2026.117368}
{S. Saha, S. Saha and N. Mahata,
	Nucl.\ Phys.\ B 1025 (2026) 117368.}

 \bibitem{Halder2026}
     \href{https://doi.org/10.1016/j.physletb.2026.140442}
     {A.K. Halder, et al., Phys. Lett. B 876 (2026) 140442.}
     
     \bibitem{Tang2024}
     \href{https://doi.org/10.1016/j.dark.2024.101568}
     {X. Tang, Y.-Z. Ma, W.-M. Dai and H.-J. He,
     	Phys. Dark Univ. 46 (2024) 101568.}
     
     \bibitem{Mandal2025}
     \href{https://doi.org/10.1016/j.dark.2025.101891}
     {G. Mandal, S. Biswas and S.K. Biswas,
     	Phys. Dark Univ. 48 (2025) 101891.}
     
     \bibitem{Sahni2008}
     \href{https://doi.org/10.1103/PhysRevD.78.103502}
     {V. Sahni, A. Shafieloo and A.A. Starobinsky,
     	Phys. Rev. D 78 (2008) 103502.}

\bibitem{Seikel2012}
\href{https://doi.org/10.1103/PhysRevD.86.083001}
{M. Seikel, S. Yahya, R. Maartens and C. Clarkson,
	Phys. Rev. D 86 (2012) 083001.}

\bibitem{Sahni2014}
\href{https://doi.org/10.1088/2041-8205/793/2/L40}
{V. Sahni, A. Shafieloo and A.A. Starobinsky,
	Astrophys. J. 793 (2014) L40.}

\bibitem{Ding2015}
\href{https://doi.org/10.1088/2041-8205/803/2/L22}
{X. Ding, M. Biesiada, S. Cao, Z. Li and Z.-H. Zhu,
	Astrophys. J. Lett. 803 (2015) L22.}

\bibitem{Zheng2016}
\href{https://doi.org/10.3847/0004-637X/825/1/17}
{X. Zheng, X. Ding, M. Biesiada, S. Cao and Z.-H. Zhu,
	Astrophys. J. 825 (2016) 017.}

\bibitem{Myrzakulov2023}
\href{https://doi.org/10.1140/epjc/s10052-023-11794-3}
{N. Myrzakulov, M. Koussour and D.J. Gogoi,
	Eur. Phys. J. C 83 (2023) 594.}

\bibitem{Myrzakulov2025}
\href{https://doi.org/10.1016/j.jheap.2025.100386}
{Y. Myrzakulov, A.H.A. Alfedeel, M. Koussour, E.I. Hassan and S. Muminov,
	J. High Energy Astrophys. 47 (2025) 100386.}

\bibitem{Qi2018}
\href{https://doi.org/10.1088/1674-4527/18/6/66}
{J.-Z. Qi, S. Cao, M. Biesiada, T.-P. Xu, Y. Wu, S.-X. Zhang and Z.-H. Zhu,
	Res. Astron. Astrophys. 18 (2018) 066.}

\bibitem{Benkenstien1981}
\href{https://doi.org/10.1103/PhysRevD.23.287}
{J.D. Bekenstein,
	Phys. Rev. D 23 (1981) 287.}

\bibitem{Cruz2020}
\href{https://doi.org/10.1016/j.nuclphysb.2020.115017}
{M. Cruz and S. Lepe,
	Nucl. Phys. B 956 (2020) 115017.}

\bibitem{Cimdiker2025}
\href{https://doi.org/10.1140/epjc/s10052-025-14498-y}
{I. Cimdiker, M.P. Dabrowski and V. Salzano,
	Eur. Phys. J. C 85 (2025) 775.}

\bibitem{Nojiri2022}
\href{https://doi.org/10.1016/j.physletb.2022.137189}
{S. Nojiri, S.D. Odintsov and T. Paul,
	Phys. Lett. B 831 (2022) 137189.}

\bibitem{Oditsov2023}
\href{https://doi.org/10.1016/j.dark.2022.101159}
{S.D. Odintsov and T. Paul,
	Phys. Dark Univ. 39 (2023) 101159.}

\bibitem{Faraoni2015}
\href{https://doi.org/10.1007/978-3-319-19240-6}
{V. Faraoni, Cosmological and Black Hole Apparent Horizons, 
	Springer, 2015.}

\bibitem{Alam2003}
\href{https://doi.org/10.1046/j.1365-8711.2003.06871.x}
{U. Alam, V. Sahni, T.D. Saini and A.A. Starobinsky,
	Mon. Not. R. Astron. Soc. 344 (2003) 1057.}

\bibitem{Gorini2003}
\href{https://doi.org/10.1103/PhysRevD.67.063509}
{V. Gorini, A. Kamenshchik and U. Moschella,
	Phys. Rev. D 67 (2003) 063509.}

\bibitem{Zimdahl2004}
\href{https://doi.org/10.1023/B:GERG.0000022584.54115.9e}
{W. Zimdahl and D. Pavon,
	Gen. Relativ. Gravit. 36 (2004) 1483.}

\bibitem{X.Zhang2005}
\href{https://arxiv.org/abs/astro-ph/0503075}
{X. Zhang,
	Phys. Lett. B 611 (2005) 1.}

\bibitem{Shahalam2015}
\href{https://doi.org/10.1093/mnras/stv083}
{M. Shahalam, S. Sami and A. Agarwal,
	Mon. Not. R. Astron. Soc. 448 (2015) 2948.}
		
	\end{thebibliography}
\end{document}